\documentclass[preprint,12pt]{elsarticle}
\usepackage{amssymb}
\usepackage{amsmath}
\usepackage{upgreek}
\usepackage{xcolor}
\usepackage{lineno} 
\biboptions{sort&compress}
\usepackage{ragged2e}
\usepackage{microtype}

\usepackage{siunitx}
\DeclareSIUnit{\wtpercent}{wt\%}

\journal{Optical Materials}

\begin{document}

\begin{frontmatter}

\title{Effect of Eu(III) complex incorporation on the terahertz dielectric response of PMMA films}

\author[ifusp]{Raiane S. de Araújo}
\author[ifusp]{Nicolas M. Kawahala}
\author[ifusp]{Ricardo K. Machado}
\author[iq-usp]{Felipe S. M. Canisares}
\author[iq-usp]{Tayne P. Pereira}
\author[iq-usp]{Hermi F. Brito}
\author[iq-usp]{Airton G. Bispo-Jr.}

\author[ifusp]{Felix G. G. Hernandez\corref{cor1}}
\ead{felixggh@if.usp.br}
\cortext[cor1]{Corresponding author.}

\affiliation[ifusp]{
    organization={Instituto de Física, Universidade de São Paulo},
    postcode={05508-090},
    city={São Paulo}, 
    state={SP},
    country={Brazil}
}
\affiliation[iq-usp]{
    organization={Institute of Chemistry, University of São Paulo},
    postcode={05508-000},
    city={São Paulo}, 
    state={SP},
    country={Brazil}
}

\begin{abstract}
Poly(methyl methacrylate) (PMMA) doped with luminescent lanthanide complexes combines visible transparency and red emission with the low terahertz (THz) losses of the polymer host matrix, but the effect of the dopant on the THz response has received little attention. Here, the THz optical and dielectric properties of drop-cast PMMA films containing \num{0}, \num{1} and \qty{10}{\wtpercent} of the [Eu(nta)$_3$(phen)] complex were determined by THz time-domain spectroscopy between \num{0.5} and \qty{5}{\THz}. The pristine film has a refractive index of about \num{1.53} and an absorption coefficient of about \qty{13}{\per\cm} at \qty{1}{\THz}, and shows a broad absorption band near \qty{3}{\THz} associated with the low-frequency vibrational dynamics of the glassy polymer matrix. Incorporating the complex lowers the refractive index to about \num{1.34} and \num{1.28} at \num{1} and \qty{10}{\wtpercent}, with most of the reduction already at \qty{1}{\wtpercent}. The complex also increases the absorption below about \qty{1.5}{\THz}, so that the loss tangent at \qty{0.5}{\THz} rises from about \num{0.05} to \num{0.12} and \num{0.16}. This additional absorption lowers the effective exponent of the disorder-induced absorption from \num{1.33} to \num{0.79} at \qty{1}{\wtpercent}, while the band near \qty{3}{\THz} becomes weaker. These findings suggest that the complex modifies the PMMA matrix during film formation, and they quantify the THz losses that accompany the luminescent functionality of these doped films.
\end{abstract}

\begin{highlights}
\item THz optical constants of Eu(III)-complex-doped PMMA films measured from 0.5 to 5 THz
\item Doping lowers the THz refractive index of PMMA from 1.53 to 1.34 already at 1 wt\%
\item The complex raises THz losses below 1.5 THz, the loss tangent reaching 0.16
\item Broad band near 3 THz from glassy PMMA dynamics is weakened by the complex
\end{highlights}

\begin{keyword}
\justifying
Terahertz time-domain spectroscopy \sep
PMMA \sep
Europium complex \sep
Refractive index \sep
Dielectric loss.
\end{keyword}

\end{frontmatter}


\section{Introduction}\label{sec:intro}

Poly(methyl methacrylate) (PMMA) is widely used as an optical material because it combines high transparency in the visible with chemical stability and easy processing into coatings and free-standing films~\cite{ali2015review,kasarova2007analysis,koike2009future}. These properties also make it a convenient host for functional dopants, among which luminescent lanthanide complexes have received particular attention~\cite{gibelli2013photoluminescent,knyazev2022luminescence,hamdalla2019effect}. Eu(III) complexes show narrow emission bands, long excited-
level lifetimes and high color purity, while their organic ligands sensitize the emission through the antenna effect~\cite{bunzli2005taking,binnemans2009lanthanidebased}. Dispersed in PMMA, they yield transparent luminescent films that have been explored for optical thermometry and luminescent solar concentrators~\cite{motta2024transparent,galyametdinov2022temperaturesensitive,canisares2026multifunctional,pereira2026optical}. The complex, however, is not necessarily a passive guest, since coordination between the carbonyl groups of PMMA and Eu(III) complexes has been proposed~\cite{zhao2018coordination}, and its incorporation may also affect the packing and morphology of the matrix.

In the THz range, PMMA is a low-loss dielectric with a refractive index of about \num{1.5} to \num{1.6} and weak dispersion, which has motivated its consideration for THz optical components and for packaging and substrates in future communication systems~\cite{naftaly2007terahertz,brodie2022comprehensive,zhai2022terahertz}. Its THz response nevertheless depends on composition and preparation, and the absorption coefficients reported at \qty{1}{\THz} differ by almost a factor of two among these studies. As in other glassy materials, the absorption arises mainly from the coupling of the radiation to low-frequency vibrational modes made infrared active by disorder~\cite{strom1974disorderinduced,taraskin2006universal}, and in PMMA it develops into a broad band near \num{2} to \qty{3}{\THz} associated with the vibrational dynamics of the glassy polymer~\cite{hashimoto2016broadband}. Terahertz time-domain spectroscopy (THz-TDS), which measures the amplitude and phase of the transmitted field, gives direct access to the complex refractive index and permittivity over this range~\cite{neu2018tutorial,koch2023terahertz,castro-camus2026terahertz} and is therefore well suited to follow how these properties change with morphology and doping~\cite{wietzke2011terahertz,fischer2013investigating,stefanato2025metallicitydriven,dutra2026engineering}.

Several THz-TDS studies have shown that additives can change the optical constants of PMMA considerably, even at low contents. Boron nitride nanotubes at \num{0.2} and \qty{0.5}{\wtpercent} raise both the refractive index and the absorption of the composites~\cite{zhai2025terahertz}, and similar studies have addressed metal oxides and graphene~\cite{bakr2024influence,bakr2025exploring}. These works, however, concern inorganic or conductive fillers. Lanthanide complexes, in turn, have been studied far less in the THz range than in the visible and near infrared, and mostly as crystalline solids, in which low-frequency vibrations give rise to absorption bands that can be tuned by the lanthanide(III) ion, the ligands and the temperature, in some cases in materials that are also luminescent~\cite{ma2017lanthanide,kumar2022development,li2024modulation}. To our knowledge, the effect of a luminescent molecular complex on the THz response of a polymer host has not been reported.

Here, we determine the THz optical and dielectric properties of free-standing PMMA films containing \num{1} and \qty{10}{\wtpercent} of the luminescent complex [Eu(nta)$_3$(phen)] (nta: 4,4,4-trifluoro-1-(2-naphthyl)-1,3-butadione;
phen: 1,10-phenanthroline) by THz-TDS between \num{0.5} and \qty{5}{\THz}. The refractive index, extinction and absorption coefficients, complex permittivity and loss tangent are compared with those of a pristine PMMA film and with literature data, and the absorption below the band near \qty{3}{\THz} is analyzed in terms of disorder-induced absorption. We find that the complex markedly lowers the refractive index of PMMA, already at \qty{1}{\wtpercent}, increases the losses below about \qty{1.5}{\THz} and weakens the vibrational band near \qty{3}{\THz}, which suggests that it modifies the PMMA matrix itself.

\section{Experimental details}

\subsection{Materials and film preparation}

The [Eu(nta)$_3$(phen)] complex (nta: 4,4,4-trifluoro-1-(2-naphthyl)-1,3-butadione;
phen: 1,10-phenanthroline) was synthesized following the procedure described in Ref.~\cite{pereira2025dual}. Briefly, EuCl$_3$(aq) and phen (1:1 molar ratio) were stirred in a methanol/water mixture at \qty{60}{\celsius} for \qty{30}{\min}. A methanolic solution of nta$^-$, generated by deprotonation with NaOH, was then added in a 3:1 nta$^-$:Eu(III) molar ratio, and the mixture was stirred at \qty{60}{\celsius} for \qty{3}{\hour}. The precipitated product was filtered, dried in a desiccator, and recrystallized by layering hexanes over a dichloromethane solution~\cite{pereira2026optical}. In this complex, the Eu(III) ion is coordinated by three bidentate nta$^-$ ligands and one bidentate ancillary phen ligand, resulting in a coordination number of eight~\cite{pereira2025dual}.

\begin{figure}[t]
    \centering
    \includegraphics[width=1.0\textwidth]{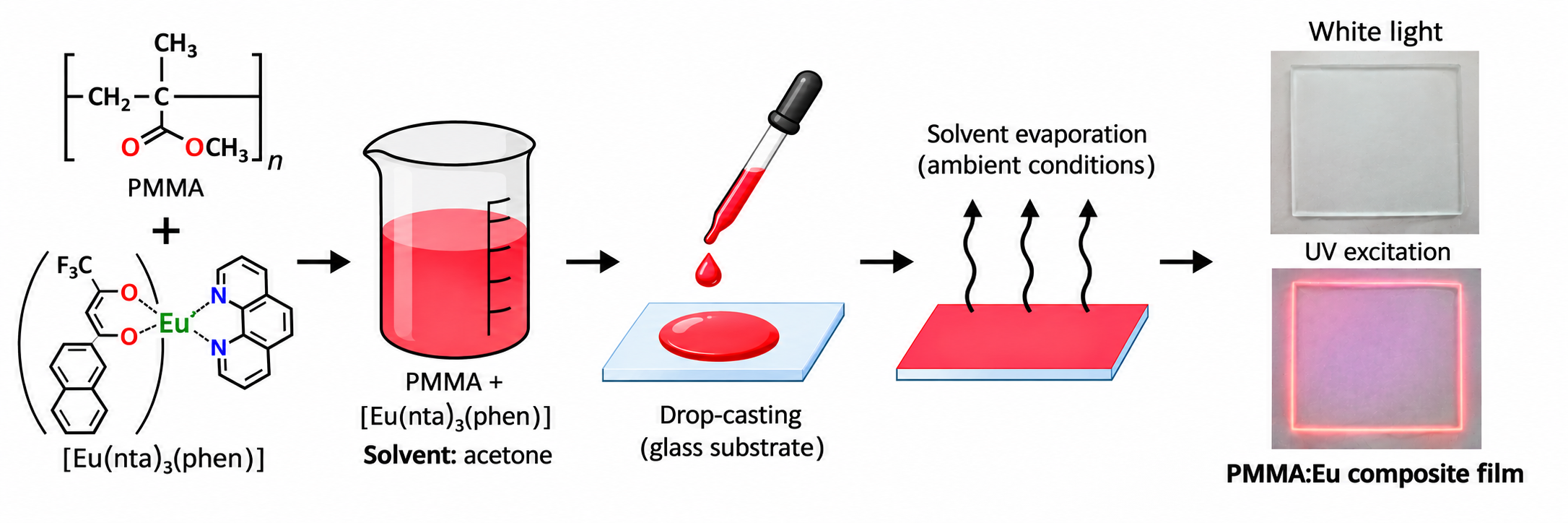}
    \caption{Preparation of the PMMA:(\qty{1}{\wtpercent})Eu and PMMA:(\qty{10}{\wtpercent})Eu films by drop-casting from acetone.  PMMA and [Eu(nta)$_3$(phen)], whose chemical structures are shown on the left (O in red, N in blue and Eu in green), are dissolved in acetone, and the solution is cast onto a glass substrate and dried under ambient conditions. The photographs on the right show a representative film under white light and under UV excitation, which reveals the red Eu(III) luminescence.}
    \label{fig:1}
\end{figure}

The polymeric films were prepared by the drop-casting method. Commercial PMMA was dissolved in acetone, and the complex was added at concentrations of \num{1} and \qty{10}{\wtpercent}, defined as the mass fraction of the complex relative to the total solid mass (\qty{0.300}{\g} per film). These solutions were cast onto 
$\num{5}\times\qty{5}{\cm\squared}$ glass substrates. A pristine (undoped) PMMA film was prepared following the same procedure. The doped films are hereafter labeled PMMA:(\qty{1}{\wtpercent})Eu and PMMA:(\qty{10}{\wtpercent})Eu. The films are transparent in the visible, exhibiting transmittance values of \num{80}--\qty{90}{\percent} between \num{500} and \qty{800}{\nm}, and display the red Eu(III) emission under UV excitation (Fig.~\ref{fig:1})~\cite{pereira2026optical}.

The thickness $d$ of each film was measured at its center, corresponding to the region probed by the THz beam, using a vernier micrometer with a resolution of 1~$\upmu$m. Since drop-cast films are not perfectly uniform, the thickness uncertainty $\delta d$ was estimated from the spatial variation across the films rather than from the instrumental resolution. Complementary measurements performed at five positions along each film using a digital caliper (10~$\upmu$m resolution) yielded mean thickness values differing from the central measurements by up to 25~$\upmu$m, with a root-mean-square deviation of 17~$\upmu$m. Based on these results, we adopted $\delta d = 20~\upmu$m for all films (Table~\ref{tab:1}), which is an order of magnitude larger than the micrometer resolution.

\begin{table}[htb]
\centering
\caption{Film thicknesses.}
\label{tab:1}
\begin{tabular}{lc}
\hline
Sample & $d$ (\unit{\um}) \\
\hline
Pristine PMMA & \num{236(20)} \\
PMMA:(\qty{1}{\wtpercent})Eu & \num{205(20)} \\
PMMA:(\qty{10}{\wtpercent})Eu & \num{124(20)} \\
\hline
\end{tabular}
\end{table}

\subsection{Terahertz time-domain spectroscopy measurements and analysis}

\begin{figure}[t]
    \centering
    \includegraphics[width=1.0\textwidth]{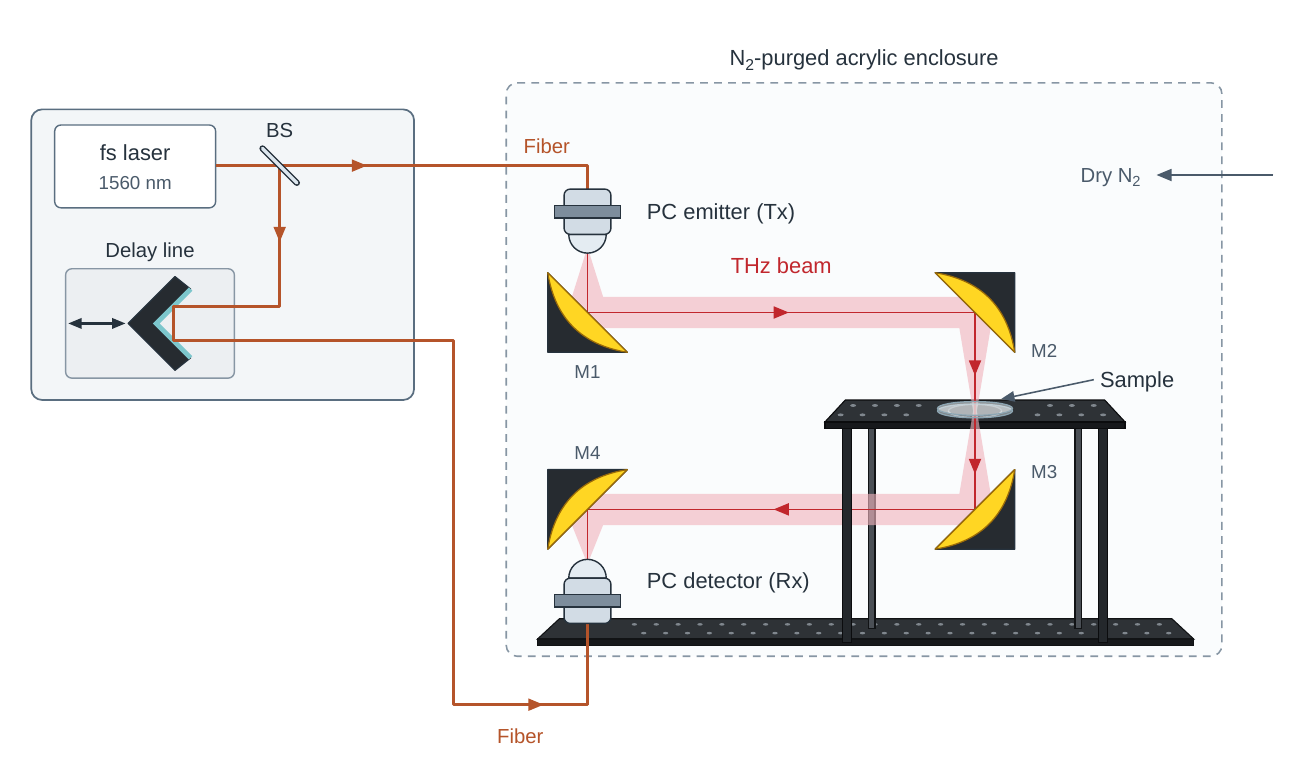}
    \caption{Schematic of the fiber-coupled THz-TDS setup. Femtosecond pulses at \qty{1560}{\nm} excite the photoconductive emitter (Tx) and, after a variable delay, gate the photoconductive detector (Rx). Off-axis parabolic mirrors (M1--M4) guide the THz beam through the sample, placed over a \qty{3}{\mm} aperture, inside an acrylic enclosure purged with dry N$_2$.}
    \label{fig:2}
\end{figure}

THz-TDS measurements were performed in transmission geometry at room temperature using a commercial fiber-coupled spectrometer (TeraFlash pro, TOPTICA Photonics). The system uses an Er-doped fiber laser (\qty{1.56}{\um}, \qty{80}{\MHz} repetition rate) to drive InGaAs photoconductive antennas for THz pulse generation and detection (Fig.~\ref{fig:2}). The THz beam is collimated, focused onto the sample position to a spot size of approximately \qty{1}{\mm}, and collected by four off-axis parabolic mirrors. Each free-standing film was positioned over a \num{3}-\unit{\mm}-diameter aperture aligned with the THz focal spot~\cite{dias2026optimizing}, and its transmitted waveform was recorded by averaging \num{500} traces. A reference waveform was measured through the empty aperture under the same experimental conditions. The beam path was continuously purged with dry nitrogen to minimize absorption by atmospheric water vapor~\cite{vanexter1989terahertz}. The analysis was restricted to the frequency range of \num{0.5}--\qty{5}{\THz}, over which all films exhibited sufficient signal-to-noise ratios for reliable extraction of their optical coefficients.

The sample and reference waveforms were processed following the procedure described in Ref.~\cite{marulanda2025windowing}. The complex transmission spectrum of each film was calculated as $T(\nu) = E_\mathrm{sam}(\nu)/E_\mathrm{ref}(\nu)$, where $E_\mathrm{sam}(\nu)$ and $E_\mathrm{ref}(\nu)$ denote the Fourier transforms of the sample and reference waveforms, respectively. Each film was treated as a homogeneous, isotropic slab surrounded by air, and multiple internal reflections were neglected owing to the relatively low refractive indices of polymers in the THz range~\cite{brodie2022comprehensive,freitas2025optical}. Within this single-pass approximation, the complex refractive index, $\tilde{n}(\nu) = n(\nu) + i\kappa(\nu)$, was obtained from the amplitude and phase of $T(\nu)$ according to~\cite{neu2018tutorial}
\begin{equation}
n(\nu) = 1 + \frac{c\,\phi(\nu)}{2\pi\nu d}, \qquad \kappa(\nu) = -\frac{c}{2\pi\nu d}\ln\!\left[\frac{(n+1)^2}{4n}\,|T(\nu)|\right],
\label{eq:singlepass}
\end{equation}
where $c$ is the speed of light in vacuum, $d$ is the film thickness, and $\phi(\nu)$ is the unwrapped phase of $T(\nu)$~\cite{jepsen2019phase}. Since $n - 1$ and $\kappa$ scale approximately as $1/d$, the thickness uncertainty was propagated as $\delta n = (n-1)\,\delta d/d$ and $\delta\kappa = \kappa\,\delta d/d$, and from these to derived quantities.

\section{Results and discussion}

\subsection{Terahertz transmission and complex refractive index}\label{sec:transmission}

\begin{figure}[t]
    \centering
    \includegraphics[width=0.90\textwidth]{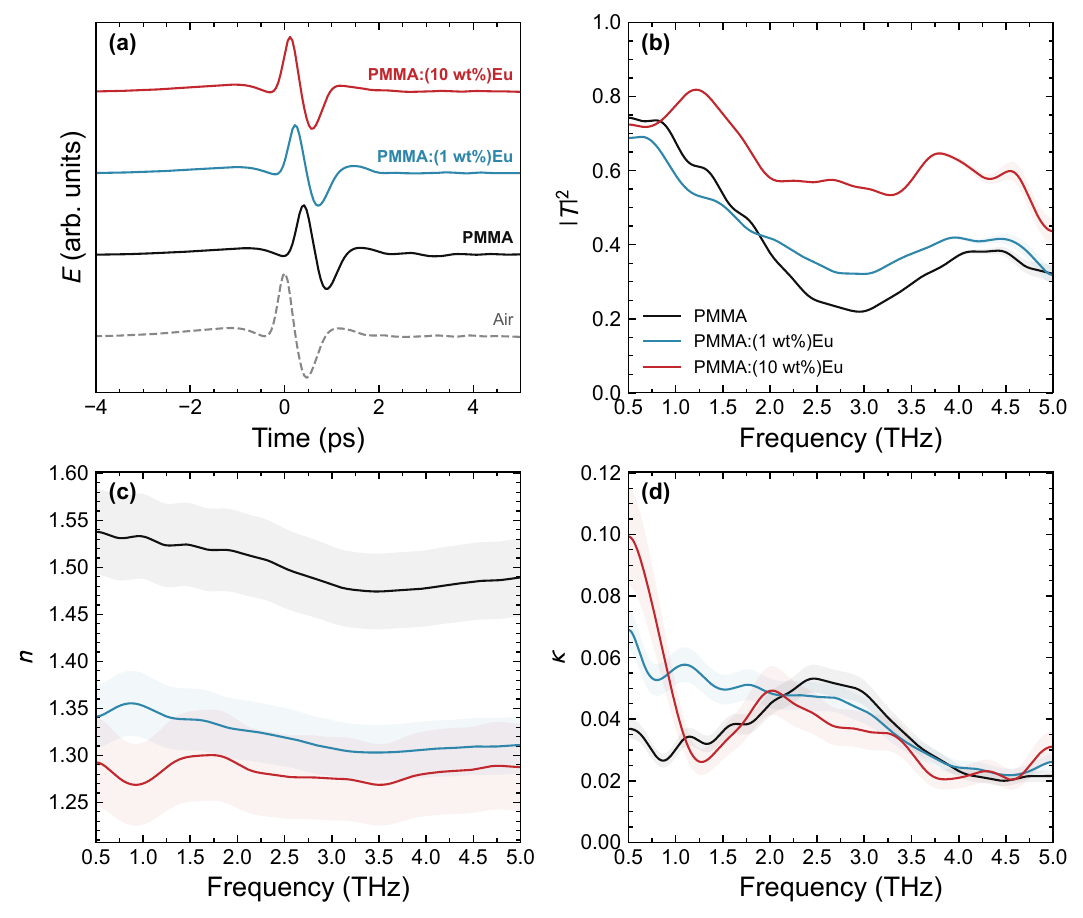}
    \caption{THz transmission and complex refractive index of pristine PMMA (black) and of the PMMA:(\qty{1}{\wtpercent})Eu (blue) and PMMA:(\qty{10}{\wtpercent})Eu (red) films. (a) Time-domain waveforms transmitted through the films and through the empty aperture (air, dashed gray), vertically offset for clarity. (b) Transmittance referenced to the air measurement. (c) Refractive index and (d) extinction coefficient. The shaded bands in (c) and (d) correspond to the thickness uncertainty $\delta d = \qty{20}{\um}$.}
    \label{fig:3}
\end{figure}

Figure~\ref{fig:3}(a) shows the THz waveforms $E(t)$ transmitted through the three films, together with the reference recorded through the empty aperture (air). The traces are vertically offset for clarity. All transmitted pulses are well resolved, with amplitudes comparable to that of the reference, and are delayed with respect to it. The delay is largest for the pristine film and decreases for the 1 and \qty{10}{\wtpercent} films, reflecting the reduction of the optical path difference $(n-1)d$ across the series.

The corresponding transmittance spectra $|T(\nu)|^2$ are shown in Fig.~\ref{fig:3}(b). They exhibit no narrow absorption lines between \num{0.5} and \qty{5}{\THz}, and for all films the transmittance decreases from about \num{0.7} at \qty{0.5}{\THz} toward a broad minimum near \qty{3}{\THz}. This minimum is already present in the pristine film and is therefore attributed to the PMMA matrix (its origin is discussed in Section~\ref{sec:absorption}), but its depth varies across the series. The transmittance falls to about \num{0.2} in the pristine film and to about \num{0.3} in the \qty{1}{\wtpercent} film, whereas in the \qty{10}{\wtpercent} film it stays above \num{0.55}, with the minimum shifted slightly to about \qty{3.3}{\THz}. The order of the spectra also changes with frequency, and below about \qty{1.5}{\THz}, it does not follow the complex concentration, as the \qty{10}{\wtpercent} film has the highest transmittance over most of this range, followed by the pristine and \qty{1}{\wtpercent} films. Above \qty{1.5}{\THz}, in contrast, the transmittance increases with the complex concentration, which in this series coincides with decreasing film thickness. The small oscillations superimposed on the spectra are residues of the internal echo that remain after windowing~\cite{marulanda2025windowing}.

Both the pulse delays and the transmittance spectra therefore depend on the thickness as well as on the optical properties of each film, and cannot be compared directly across the series. This comparison is made with the complex refractive index, shown in Figs.~\ref{fig:3}(c) and (d), whose values at representative frequencies are summarized in Table~\ref{tab:2} together with literature data for PMMA. In the pristine film, $n$ decreases from about \num{1.54} at \qty{0.5}{\THz} to about \num{1.47} near \qty{3.5}{\THz} and then rises slightly, following the dispersion of bulk PMMA~\cite{hashimoto2016broadband}. Reported values of $n$ at \qty{1}{\THz} range from about \num{1.53} to \num{1.62}, depending on the sample~\cite{naftaly2007terahertz,hashimoto2016broadband,zhai2025terahertz,brodie2022comprehensive}, and the value of about \num{1.53} found here lies at the lower end of this range. Incorporating the complex lowers the refractive index well beyond the uncertainty $\delta n$, to about \num{1.34} in the \qty{1}{\wtpercent} film and \num{1.28} in the \qty{10}{\wtpercent} film, with most of the reduction already occurring at \qty{1}{\wtpercent}, and weakens its dispersion to less than \num{0.05} over the measured range.

The extinction coefficient $\kappa$ of the pristine film, shown in Fig.~\ref{fig:3}(d), goes through a broad maximum of about \num{0.05} between \num{2.5} and \qty{3}{\THz}, the counterpart of the transmittance minimum in Fig.~\ref{fig:3}(b), and decreases to about \num{0.02} above \qty{4}{\THz}. A similar band has been observed in bulk PMMA, whose imaginary permittivity peaks at about \qty{2.3}{\THz}~\cite{hashimoto2016broadband}, corresponding to $\kappa\approx\num{0.06}$. The complex modifies $\kappa$ in two spectral regions. Near the band [Fig.~\ref{fig:3}(d)], the maximum becomes weaker, slightly in the \qty{1}{\wtpercent} film and more clearly in the \qty{10}{\wtpercent} film, where it reaches about \num{0.036}, a reduction that exceeds the uncertainty $\delta\kappa$. Below about \qty{1.5}{\THz}, $\kappa$ of the doped films increases steeply toward low frequencies and reaches \num{0.08}--\num{0.11} at \qty{0.5}{\THz}, whereas that of the pristine film stays below \num{0.04}. Above about \qty{3.5}{\THz}, in contrast, the three films have similar values of $\kappa$, around \num{0.02}.

Large changes in the THz optical constants of PMMA at low dopant contents have also been reported for boron nitride nanotubes at \num{0.2} and \qty{0.5}{\wtpercent}, where they were attributed either to the dopant itself or to extrinsic effects such as local modification of the matrix~\cite{zhai2025terahertz}. In the present films, possible contributions include changes in molecular packing, density and morphology introduced by the complex during film formation.

\begin{table}[p]
\centering
\caption{Terahertz optical and dielectric properties of pristine PMMA and PMMA:Eu films, with literature values for PMMA. Parentheses indicate uncertainties in the last digits. Empty cells indicate values not reported. $^\mathrm{a}$Average over the measured range. $^\mathrm{b}$Calculated from the fitted parameters of Eq.~\eqref{eq:strom} reported in the cited work. $^\mathrm{c}$Read from Fig.~1 of the cited work.}
\label{tab:2}
\footnotesize
\setlength{\tabcolsep}{3pt}
\begin{tabular}{@{}llccccc@{}}
\hline
Material & Property & \qty{0.5}{\THz} & \qty{1.0}{\THz} & \qty{2.0}{\THz} & \qty{3.0}{\THz} & \qty{4.0}{\THz} \\
\hline
Pristine PMMA
& $n$                       & \num{1.54(5)}   & \num{1.53(5)}   & \num{1.52(4)}   & \num{1.48(4)}   & \num{1.48(4)}   \\
& $\kappa$                  & \num{0.036(3)}  & \num{0.030(3)}  & \num{0.046(4)}  & \num{0.049(4)}  & \num{0.023(2)}  \\
& $\alpha$ (\unit{\per\cm}) & \num{7.6(6)}    & \num{12.6(11)}  & \num{38(3)}     & \num{62(5)}     & \num{38(3)}     \\
& $\varepsilon_1$           & \num{2.37(14)}  & \num{2.35(14)}  & \num{2.30(13)}  & \num{2.19(12)}  & \num{2.18(12)}  \\
& $\varepsilon_2$           & \num{0.112(13)} & \num{0.093(11)} & \num{0.138(16)} & \num{0.145(16)} & \num{0.068(8)}  \\
& $\tan\delta$              & \num{0.047(8)}  & \num{0.039(7)}  & \num{0.060(10)} & \num{0.066(11)} & \num{0.031(5)}  \\
\hline
PMMA:(\qty{1}{\wtpercent})Eu
& $n$                       & \num{1.34(3)}   & \num{1.35(3)}   & \num{1.33(3)}   & \num{1.31(3)}   & \num{1.31(3)}   \\
& $\kappa$                  & \num{0.081(8)}  & \num{0.057(6)}  & \num{0.048(5)}  & \num{0.043(4)}  & \num{0.024(2)}  \\
& $\alpha$ (\unit{\per\cm}) & \num{17.0(17)}  & \num{24.0(23)}  & \num{40(4)}     & \num{54(5)}     & \num{40(4)}     \\
& $\varepsilon_1$           & \num{1.78(9)}   & \num{1.83(9)}   & \num{1.76(9)}   & \num{1.71(8)}   & \num{1.71(8)}   \\
& $\varepsilon_2$           & \num{0.22(3)}   & \num{0.155(19)} & \num{0.128(16)} & \num{0.113(14)} & \num{0.063(8)}  \\
& $\tan\delta$              & \num{0.12(2)}   & \num{0.085(15)} & \num{0.073(12)} & \num{0.066(11)} & \num{0.037(6)}  \\
\hline
PMMA:(\qty{10}{\wtpercent})Eu
& $n$                       & \num{1.30(5)}   & \num{1.27(4)}   & \num{1.29(5)}   & \num{1.27(4)}   & \num{1.28(5)}   \\
& $\kappa$                  & \num{0.106(17)} & \num{0.043(7)}  & \num{0.050(8)}  & \num{0.036(6)}  & \num{0.021(3)}  \\
& $\alpha$ (\unit{\per\cm}) & \num{22(4)}     & \num{18(3)}     & \num{42(7)}     & \num{45(7)}     & \num{35(6)}     \\
& $\varepsilon_1$           & \num{1.67(13)}  & \num{1.61(11)}  & \num{1.66(12)}  & \num{1.62(11)}  & \num{1.64(12)}  \\
& $\varepsilon_2$           & \num{0.27(5)}   & \num{0.11(2)}   & \num{0.13(3)}   & \num{0.092(18)} & \num{0.053(11)} \\
& $\tan\delta$              & \num{0.16(5)}   & \num{0.068(18)} & \num{0.08(2)}   & \num{0.057(15)} & \num{0.033(9)}  \\
\hline
PMMA sheet
& $n$$^\mathrm{a}$                       &              & \num{1.61(1)}  & & & \\
Ref.~\cite{naftaly2007terahertz}
& $\alpha$ (\unit{\per\cm})$^\mathrm{b}$ & \num{3.8(6)} & \num{14.3(19)} & & & \\
\hline
Cast PMMA
& $n$                       & \num{1.63}  & \num{1.62}  & & & \\
Ref.~\cite{zhai2025terahertz}
& $\alpha$ (\unit{\per\cm}) & \num{6.16}  & \num{13.97} & & & \\
& $\varepsilon_1$           & \num{2.66}  & \num{2.62}  & & & \\
& $\tan\delta$              & \num{0.01}  & \num{0.02}  & & & \\
\hline
Commercial PMMA
& $n$                       & \num{1.63}  &             & \num{1.59}  & & \\
Ref.~\cite{zhai2022terahertz}
& $\alpha$ (\unit{\per\cm}) & \num{2.5}   &             & \num{22}    & & \\
& $\varepsilon_1$           & \num{2.66}  & \num{2.63}  & \num{2.52}  & & \\
& $\tan\delta$              & \num{0.015} & \num{0.022} & \num{0.033} & & \\
\hline
Printed PMMA
& $n$                       &             & \num{1.53}  &             & & \\
Ref.~\cite{brodie2022comprehensive}
& $\alpha$ (\unit{\per\cm}) &             & \num{23.1}  &             & & \\
\hline
Bulk PMMA
& $\varepsilon_1$$^\mathrm{c}$ & \num{2.59} & \num{2.56} & \num{2.49} & \num{2.37} & \num{2.37} \\
Ref.~\cite{hashimoto2016broadband}
& $\varepsilon_2$$^\mathrm{c}$ & \num{0.06} & \num{0.10} & \num{0.18} & \num{0.16} & \num{0.09} \\
\hline
\end{tabular}
\end{table}

\subsection{Terahertz absorption and dielectric loss}\label{sec:absorption}

\begin{figure}[t]
\centering
\includegraphics[width=1.0\textwidth]{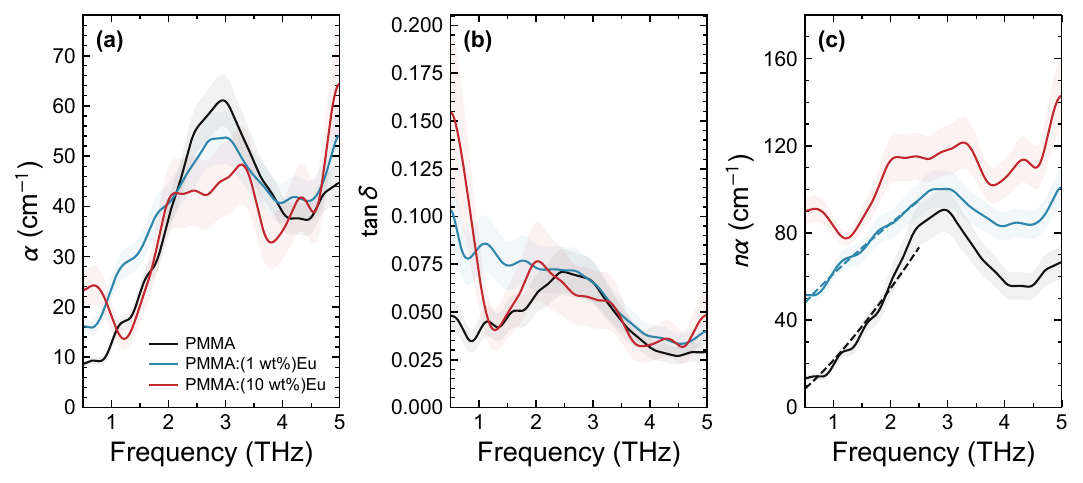}
\caption{Terahertz absorption and dielectric losses of pristine PMMA (black) and of the PMMA:(\qty{1}{\wtpercent})Eu (blue) and PMMA:(\qty{10}{\wtpercent})Eu (red) films. (a) Absorption coefficient, (b) loss tangent and (c) product $n\alpha$. In (c), the curves of the \num{1} and \qty{10}{\wtpercent} films are vertically offset by +30 and +60~\unit{\per\cm}, respectively, for clarity. The dashed lines are fits to Eq.~\eqref{eq:strom} between \num{0.5} and \qty{2.5}{\THz} for the pristine and \qty{1}{\wtpercent} films, and the dotted lines extend them to \qty{3}{\THz}. The shaded bands correspond to the thickness uncertainty $\delta d = \qty{20}{\um}$.}
\label{fig:4}
\end{figure}

Figure~\ref{fig:4}(a) shows the absorption coefficient $\alpha(\nu) = 4\pi\nu\kappa(\nu)/c$, the quantity commonly used to compare the THz attenuation of different materials. At \qty{1}{\THz}, $\alpha$ of the pristine film is about \qty{13}{\per\cm}, at the lower end of the range reported for PMMA, from about \num{13} to \qty{23}{\per\cm}~\cite{naftaly2007terahertz,zhai2025terahertz,brodie2022comprehensive} (Table~\ref{tab:2}). A practical criterion for THz components is the frequency up to which $\alpha$ remains below \qty{10}{\per\cm}, which limits the intensity loss to \qty{95}{\percent} over a thickness of \qty{3}{\mm}~\cite{brodie2022comprehensive}. For the pristine film this frequency is about \qty{0.8}{\THz}, whereas the doped films exceed this threshold over the whole measured range, since the additional absorption below \qty{1.5}{\THz} raises $\alpha$ at \qty{0.5}{\THz} by a factor of two to three, to about \num{17} and \qty{22}{\per\cm} in the \num{1} and \qty{10}{\wtpercent} films. At higher frequencies, $\alpha$ follows the band discussed above, with maxima near \qty{3}{\THz} of about \num{61}, \num{54} and \qty{48}{\per\cm} in the pristine, \num{1} and \qty{10}{\wtpercent} films, respectively.

The complex permittivity follows from $\tilde{\varepsilon} = \varepsilon_1 + i\varepsilon_2 = \tilde{n}^2$, assuming a nonmagnetic response, so that $\varepsilon_1 = n^2-\kappa^2$ and $\varepsilon_2 = 2n\kappa$, with values at representative frequencies listed in Table~\ref{tab:2}. Their ratio defines the loss tangent, $\tan\delta = \varepsilon_2/\varepsilon_1$, commonly used to quantify dielectric losses~\cite{zhai2022terahertz} and shown in Fig.~\ref{fig:4}(b). For the pristine film, $\tan\delta$ stays between about \num{0.03} and \num{0.07}, with a maximum near \qty{2.5}{\THz}, above the values of \num{0.015} to \num{0.033} reported by Zhai~\textit{et al.} between \num{0.5} and \qty{2}{\THz} for a PMMA sample with correspondingly lower absorption~\cite{zhai2022terahertz}. Because $\tan\delta$ scales approximately as $\kappa/n$ for $\kappa\ll n$, the lower refractive index of the doped films enhances the increase of their losses at low frequencies. At \qty{0.5}{\THz}, $\tan\delta$ reaches about \num{0.12} and \num{0.16} in the \num{1} and \qty{10}{\wtpercent} films, compared with about \num{0.05} in the pristine film. Above about \qty{2}{\THz}, in contrast, the three films have similar losses within the uncertainty, even though the band in $\kappa$ is weaker in the doped films. At \qty{4}{\THz}, $\tan\delta$ is about \num{0.03} for all films.

The frequency dependence of the absorption below the band was analyzed with the power law reported by Strom~\textit{et al.} for disorder-induced far-infrared absorption in amorphous solids~\cite{strom1974disorderinduced},
\begin{equation}
n(\nu)\,\alpha(\nu) = A\left(\frac{\nu}{\nu_0}\right)^{\beta},
\label{eq:strom}
\end{equation}
where $A$ is the value of $n\alpha$ at the reference frequency $\nu_0 = \qty{1}{\THz}$ and $\beta$ is a phenomenological exponent. In this picture, the absorption arises from the coupling of the radiation to low-frequency vibrational modes made infrared active by disorder, so that $\alpha(\nu) = C(\nu)\,g(\nu)$, where $C(\nu)$ is the light--vibration coupling coefficient and $g(\nu)$ is the vibrational density of states~\cite{taraskin2006universal,hashimoto2016broadband}. A frequency-independent coupling and a Debye-like density of states give $\beta = 2$, close to the values of \num{1.6} to \num{2.0} found by Strom \textit{et al.} for a variety of glasses and polymers, including \num{1.7} for PMMA~\cite{strom1974disorderinduced}. In PMMA, however, the coupling coefficient increases approximately linearly with frequency in the THz range, and the density of states shows an excess over the Debye behavior, the boson peak, near \qty{0.5}{\THz}~\cite{hashimoto2016broadband}, so that $\beta$ depends on the frequency range considered.

Equation~\eqref{eq:strom} was fitted by linear regression of $\ln(n\alpha)$ versus $\ln(\nu/\nu_0)$ between \num{0.5} and \qty{2.5}{\THz} [Fig.~\ref{fig:4}(c)]. Since this range approaches the band, where the power law ceases to hold~\cite{strom1974disorderinduced}, $\beta$ should be regarded as an effective exponent for this range. Because $n-1$ and $\alpha$ scale approximately as $1/d$, the thickness uncertainty mainly affects $A$ and has little effect on $\beta$, which is therefore the more robust parameter for comparing the films. For the pristine film, the fit gives $\beta = \num{1.33(1)}$ and $A = \qty{21.7}{\per\cm}$ ($R^2 = \num{0.955}$), within the range of \num{1.17} to \num{1.9} reported for PMMA~\cite{strom1974disorderinduced,naftaly2007terahertz,zhai2022terahertz,zhai2025terahertz}. In the \qty{1}{\wtpercent} film, the exponent decreases to $\beta = \num{0.79(1)}$ ($A = \qty{31.3}{\per\cm}$, $R^2 = \num{0.984}$). Since $\varepsilon_2 = nc\alpha/(2\pi\nu)$, an exponent below unity implies that $\varepsilon_2$ decreases with frequency, which reflects the increase of $\kappa$ toward low frequencies in this film [Fig.~\ref{fig:3}(d)], so that the additional absorption introduced by the complex dominates the fitted range. In the \qty{10}{\wtpercent} film, where this contribution is stronger, a single power law no longer describes the data ($\beta = \num{0.56(1)}$, $A = \qty{27.9}{\per\cm}$, $R^2 = \num{0.39}$), and the fit is therefore not shown in Fig.~\ref{fig:4}(c).

Within the same framework, the band near \qty{3}{\THz} marks the range where the power law ceases to hold. In the pristine film, $\varepsilon_2$ reaches its maximum between \num{2} and \qty{3}{\THz} (Table~\ref{tab:2}), close to the maximum at about \qty{2.3}{\THz} found in bulk PMMA, whose line shape follows that of the Raman susceptibility and has been related to the high-energy limit of the boson peak~\cite{hashimoto2016broadband}. The band therefore reflects the low-frequency vibrational dynamics of the glassy matrix. Its weakening in the doped films, together with the additional absorption at low frequencies and the lower refractive index, suggests that the complex modifies the vibrational response of the PMMA matrix itself, consistent with the changes in packing, density and morphology discussed above.

\section{Conclusion}

The THz response of drop-cast PMMA films containing \num{0}, \num{1} and \qty{10}{\wtpercent} of the [Eu(nta)$_3$(phen)] complex was characterized by THz time-domain spectroscopy between \num{0.5} and \qty{5}{\THz}. The pristine film has a refractive index of about \num{1.53} and an absorption coefficient of about \qty{13}{\per\cm} at \qty{1}{\THz}, at the lower end of the values reported for PMMA, and shows a broad absorption band near \qty{3}{\THz} associated with the low-frequency vibrational dynamics of the glassy polymer matrix.

Incorporating the Eu(III) complex changes this response well beyond the measurement uncertainty, even at the lowest concentration. The refractive index decreases to about \num{1.34} and \num{1.28} in the \num{1} and \qty{10}{\wtpercent} films, with most of the reduction already occurring at \qty{1}{\wtpercent}. The doped films also absorb more below about \qty{1.5}{\THz}, and since their refractive index is lower, the loss tangent at \qty{0.5}{\THz} rises from about \num{0.05} to \num{0.12} and \num{0.16}. This additional absorption lowers the effective exponent of the disorder-induced absorption from \num{1.33} to \num{0.79} at \qty{1}{\wtpercent} and prevents a description by a single power law at \qty{10}{\wtpercent}. Near \qty{3}{\THz}, in contrast, the band becomes weaker in the doped films. Together, these changes suggest that the complex modifies the PMMA matrix itself during film formation.

For applications that combine the visible transparency and Eu(III) luminescence of these films with THz transmission, the complex thus lowers the refractive index and increases the losses below about \qty{1.5}{\THz}, already at \qty{1}{\wtpercent}, while leaving the absorption above about \qty{3.5}{\THz} essentially unchanged.

\section*{CRediT authorship contribution statement}
\textbf{R. S. A.:} Investigation, Formal analysis, Writing -- original draft, Writing -- review \& editing. \textbf{N. M. K.:} Investigation, Formal analysis, Writing -- review \& editing. \textbf{R. K. M.:} Investigation. \textbf{F. S. M. C.:} Investigation. \textbf{T. P. P.:} Investigation. \textbf{H. F. B.:} Resources, Funding acquisition, Supervision, Writing -- review \& editing. \textbf{A. G. B.-Jr.:} Resources, Writing -- review \& editing. \textbf{F. G. G. H.:} Resources, Funding acquisition, Supervision, Project administration, Writing -- review \& editing.

\section*{Declaration of competing interest}
The authors declare no competing interests.

\section*{Acknowledgements}
We acknowledge financial support from the São Paulo Research Foundation (FAPESP) under Grant Nos. 2021/12470-8, 2023/04245-0, 2023/16742-8, and 2026/15952-7. R.S.A. acknowledges financial support through Project No.~2025/1204,
awarded under the 1st Joint Call between the University of São Paulo
(USP) and the Brazilian Center for Research in Energy and Materials
(CNPEM). F.G.G.H. acknowledges support from the National Council for Scientific and Technological Development (CNPq) Grant No. 306550/2023-7. H.F.B. thanks FAPESP (2021/08111-2). INCT-LumiNanoTec (CNPq/SECTICS/CAPES/FAPs No. 408501/2024-3) is acknowledged for financial support. A.G.B.J. thanks the Support Program for New Faculty at USP from PRPI--USP and FAPESP (2025/08634-6). F.S.M. thanks FAPESP (2023/16684-8) for a postdoctoral scholarship. T.P.P. thanks FAPESP (2025/04765-9) for an undergraduate scholarship.

\bibliographystyle{elsarticle-num}
\bibliography{bibl}

@article{ali2015review,
  title = {A {{Review}} of the {{Properties}} and {{Applications}} of {{Poly}} ({{Methyl Methacrylate}}) ({{PMMA}})},
  author = {Ali, Umar and Karim, Khairil Juhanni Bt. Abd and Buang, Nor Aziah},
  year = 2015,
  journal = {Polymer Reviews},
  volume = {55},
  pages = {678--705},
  doi = {10.1080/15583724.2015.1031377}
}

@article{kasarova2007analysis,
  title = {Analysis of the Dispersion of Optical Plastic Materials},
  author = {Kasarova, Stefka Nikolova and Sultanova, Nina Georgieva and Ivanov, Christo Dimitrov and Nikolov, Ivan Dechev},
  year = 2007,
  journal = {Optical Materials},
  volume = {29},
  pages = {1481--1490},
  doi = {10.1016/j.optmat.2006.07.010},
}

@article{koike2009future,
  title = {The Future of Plastic Optical Fiber},
  author = {Koike, Yasuhiro and Asai, Makoto},
  year = 2009,
  journal = {NPG Asia Materials},
  volume = {1},
  pages = {22--28},
  doi = {10.1038/asiamat.2009.2},
}

@article{gibelli2013photoluminescent,
  title = {Photoluminescent {{PMMA}} Polymer Films Doped with {{Eu3}}+-{$\beta$}-Diketonate Crown Ether Complex},
  author = {Gibelli, Edison B. and Kai, Jiang and Teotonio, Ercules E.S. and Malta, Oscar L. and Felinto, Maria C.F.C. and Brito, Hermi F.},
  year = 2013,
  journal = {Journal of Photochemistry and Photobiology A: Chemistry},
  volume = {251},
  pages = {154--159},
  doi = {10.1016/j.jphotochem.2012.10.015}
}

@article{knyazev2022luminescence,
  title = {Luminescence Behavior of {{PMMA}} Films Doped with {{Tb}}({{III}}) and {{Eu}}({{III}}) Complexes},
  author = {Knyazev, Andrey A. and Krupin, Aleksandr S. and Galyametdinov, Yuriy G.},
  year = 2022,
  journal = {Journal of Luminescence},
  volume = {242},
  pages = {118609},
  doi = {10.1016/j.jlumin.2021.118609}
}

@article{hamdalla2019effect,
  title = {Effect of Rare Earth Elements on the Structural and Optical Properties of {{PMMA}} for Possible Uses in Polymer Optical Communications},
  author = {Hamdalla, Taymour A. and Hanafy, Taha A. and Seleim, Seleim M.},
  year = 2019,
  journal = {Phase Transitions},
  volume = {92},
  pages = {603--613},
  doi = {10.1080/01411594.2019.1597360}
}

@article{bunzli2005taking,
  title = {Taking Advantage of Luminescent Lanthanide Ions},
  author = {B{\"u}nzli, Jean-Claude G. and Piguet, Claude},
  year = 2005,
  journal = {Chemical Society Reviews},
  volume = {34},
  pages = {1048},
  doi = {10.1039/b406082m}
}

@article{binnemans2009lanthanidebased,
  title = {Lanthanide-{{Based Luminescent Hybrid Materials}}},
  author = {Binnemans, Koen},
  year = 2009,
  journal = {Chemical Reviews},
  volume = {109},
  pages = {4283--4374},
  doi = {10.1021/cr8003983}
}

@article{motta2024transparent,
  title = {Transparent and Colour-Neutral Luminescent Solar Concentrators Using Bright {{Eu}}{\textsuperscript{3+}} Supramolecular Cages towards Photovoltaic Windows},
  author = {Motta, Irene and Bottaro, Gregorio and Rando, Maria and Rancan, Marzio and Seraglia, Roberta and Armelao, Lidia},
  year = 2024,
  journal = {Journal of Materials Chemistry A},
  volume = {12},
  pages = {22516--22527},
  doi = {10.1039/D4TA03244F}
}

@article{galyametdinov2022temperaturesensitive,
  title = {Temperature-{{Sensitive Chameleon Luminescent Films Based}} on {{PMMA Doped}} with {{Europium}}({{III}}) and {{Terbium}}({{III}}) {{Anisometric Complexes}}},
  author = {Galyametdinov, Yuriy G. and Krupin, Aleksandr S. and Knyazev, Andrey A.},
  year = 2022,
  journal = {Inorganics},
  volume = {10},
  pages = {94},
  doi = {10.3390/inorganics10070094}
}

@article{canisares2026multifunctional,
  title = {Multifunctional {{Luminescent Solar Concentrator Integrating Optical Thermometry Based}} on {{PMMA}}/{{Eu}}{{{\textsuperscript{III}}}} -{{Complex Films}} for {{Smart Windows}}},
  author = {Canisares, Felipe and V. Corr{\^e}a, Mariana and Izidoro, Juliana and S. Santos, Paulo R. and A. Neto, Jo{\~a}o H. and Ellena, Javier A. and {Bispo-Jr}, Airton G. and F. C. Felinto, Maria Claudia and Malta, Oscar L. and Brito, Hermi F.},
  year = 2026,
  journal = {ACS Applied Materials \& Interfaces},
  volume = {18},
  pages = {39001--39013},
  doi = {10.1021/acsami.6c03810}
}

@article{pereira2026optical,
  title = {Optical Ratiometric Thermometry Combining {{Raman}} and Luminescence Bands in {{PMMA}}/{{EuIII}} Complex Films},
  author = {Pereira, Tayne P. and Canisares, Felipe S. M. and Marques, Leandro R. and Ando, R{\^o}mulo A. and Brito, Hermi F. and {Bispo-Jr}, Airton G.},
  year = 2026,
  journal = {Spectrochimica Acta Part A: Molecular and Biomolecular Spectroscopy},
  volume = {348},
  pages = {127177},
  doi = {10.1016/j.saa.2025.127177}
}

@article{zhao2018coordination,
  title = {The {{Coordination}} and {{Luminescence}} of the {{Eu}}({{III}}) {{Complexes}} with the {{Polymers}} ({{PMMA}}, {{PVP}})},
  author = {Zhao, Weican and Shao, Haifeng and Yu, Guang and Hou, Yanjun and Wang, Shuhong},
  year = 2018,
  journal = {Polymers},
  volume = {10},
  pages = {508},
  doi = {10.3390/polym10050508}
}

@article{naftaly2007terahertz,
  title = {Terahertz {{Time-Domain Spectroscopy}} for {{Material Characterization}}},
  author = {Naftaly, Mira and Miles, Robert E.},
  year = 2007,
  journal = {Proceedings of the IEEE},
  volume = {95},
  pages = {1658--1665},
  doi = {10.1109/JPROC.2007.898835}
}

@article{brodie2022comprehensive,
  title = {Comprehensive Study of {{3D}} Printing Materials over the Terahertz Regime: Absorption Coefficient and Refractive Index Characterizations},
  author = {Brodie, C. Harrison and Spotts, Isaac and Reguigui, Hajer and Leclerc, Camille A. and Mitchell, Michael E. and Holzman, Jonathan F. and Collier, Christopher M.},
  year = 2022,
  journal = {Optical Materials Express},
  volume = {12},
  pages = {3379--3402},
  doi = {10.1364/OME.465820},
}

@article{zhai2022terahertz,
  title = {Terahertz {{Dielectric Characterization}} of {{Low-Loss Thermoplastics}} for {{6G Applications}}},
  author = {Zhai, Min and Locquet, Alexandre and Citrin, D. S.},
  year = 2022,
  journal = {International Journal of Wireless Information Networks},
  volume = {29},
  pages = {269--274},
  doi = {10.1007/s10776-022-00554-x}
}

@article{strom1974disorderinduced,
  title = {Disorder-Induced Far Infrared Absorption in Amorphous Materials},
  author = {Strom, U. and Hendrickson, J. R. and Wagner, R. J. and Taylor, P. C.},
  year = 1974,
  journal = {Solid State Communications},
  volume = {15},
  pages = {1871--1875},
  doi = {10.1016/0038-1098(74)90106-9}
}

@article{taraskin2006universal,
  title = {Universal {{Features}} of {{Terahertz Absorption}} in {{Disordered Materials}}},
  author = {Taraskin, S. N. and Simdyankin, S. I. and Elliott, S. R. and Neilson, J. R. and Lo, T.},
  year = 2006,
  journal = {Physical Review Letters},
  volume = {97},
  pages = {055504},
  doi = {10.1103/PhysRevLett.97.055504}
}

@article{hashimoto2016broadband,
  title = {Broadband Terahertz Time-Domain Spectroscopy and Low-Frequency {{Raman}} Scattering of Glassy Polymers: {{Boson}} Peak of {{PMMA}}},
  author = {Hashimoto, Yusuke and Mori, Tatsuya and Kojima, Seiji},
  year = 2016,
  journal = {Molecular Crystals and Liquid Crystals},
  volume = {629},
  pages = {258--263},
  doi = {10.1080/15421406.2015.1105042}
}

@article{neu2018tutorial,
  title = {Tutorial: {{An}} Introduction to Terahertz Time Domain Spectroscopy ({{THz-TDS}})},
  shorttitle = {Tutorial},
  author = {Neu, Jens and Schmuttenmaer, Charles A.},
  year = 2018,
  journal = {Journal of Applied Physics},
  volume = {124},
  pages = {231101},
  publisher = {American Institute of Physics},
  doi = {10.1063/1.5047659}
}

@article{koch2023terahertz,
  title = {Terahertz Time-Domain Spectroscopy},
  author = {Koch, Martin and Mittleman, Daniel M. and Ornik, Jan and {Castro-Camus}, Enrique},
  year = 2023,
  journal = {Nature Reviews Methods Primers},
  volume = {3},
  pages = {48},
  doi = {10.1038/s43586-023-00232-z}
}

@article{castro-camus2026terahertz,
  title = {Terahertz and Mm-{{Wave Research}} in {{Latin America}}},
  author = {{Castro-Camus}, Enrique and Ferrusca, Daniel and Carpenter, John and Hughes, David and Qureshi, Naser and Freitas, Raul O. and Strupiechonski, Elodie and Oblitas, Jimy and {Alfaro-Gomez}, Mariana and {Gomez-Sepulveda}, Alma Montserrat and Hernandez, Felix G. G. and Sanjuan, Federico and {Ortiz-Martinez}, Monica},
  year = 2026,
  journal = {Journal of Infrared, Millimeter, and Terahertz Waves},
  volume = {47},
  pages = {27},
  doi = {10.1007/s10762-026-01131-6}
}

@article{wietzke2011terahertz,
  title = {Terahertz Spectroscopy on Polymers: {{A}} Review of Morphological Studies},
  shorttitle = {Terahertz Spectroscopy on Polymers},
  author = {Wietzke, S. and Jansen, C. and Reuter, M. and Jung, T. and Kraft, D. and Chatterjee, S. and Fischer, B.M. and Koch, M.},
  year = 2011,
  journal = {Journal of Molecular Structure},
  volume = {1006},
  pages = {41--51},
  doi = {10.1016/j.molstruc.2011.07.036},
}

@article{fischer2013investigating,
  title = {Investigating {{Material Characteristics}} and {{Morphology}} of {{Polymers Using Terahertz Technologies}}},
  author = {Fischer, Bernd M. and Wietzke, Steffen and Reuter, Marco and Peters, Ole and Gente, Ralf and Jansen, Christian and Vieweg, Nico and Koch, Martin},
  year = 2013,
  journal = {IEEE Transactions on Terahertz Science and Technology},
  volume = {3},
  pages = {259--268},
  doi = {10.1109/TTHZ.2013.2255916},
}

@article{stefanato2025metallicitydriven,
  title = {Metallicity-Driven Polar Transitions in Topological Epilayers},
  author = {Stefanato, Eduardo D. and Kawahala, Nicolas M. and Kawata, Bianca A. and Rappl, Paulo H. O. and Abramof, Eduardo and Hernandez, Felix G. G.},
  year = 2025,
  journal = {Communications Physics},
  volume = {8},
  pages = {419},
  publisher = {Nature Publishing Group},
  doi = {10.1038/s42005-025-02330-8},
  copyright = {2025 The Author(s)}
}

@article{dutra2026engineering,
  title = {Engineering a {{Correlated Narrow}}-{{Gap Semiconductor}}: {{Effects}} of {{Ga Substitution}} in {{EuZn}}{\textsubscript{2}} {{P}}{\textsubscript{2}}},
  shorttitle = {Engineering a {{Correlated Narrow}}-{{Gap Semiconductor}}},
  author = {Dutra, Mateus and Marulanda, Esteban and Vasques, Gustavo G. and Oliveira, Jaime Ferreira and Sabino, Pedro C. and Delgado, Rebeca Brigato and Mendon{\c c}a-Fereira, Leticie and Benvenho, Adriano R. V. and Baggio-Saitovitch, Elisa and Machado, Ricardo K. and Kawahala, Nicolas M. and Munevar, Julian and Avila, Marcos A. and Hernandez, Felix G. G.},
  year = 2026,
  journal = {Advanced Electronic Materials},
  volume = {12},
  pages = {e70474},
  doi = {10.1002/aelm.70474}
}

@article{zhai2025terahertz,
  title = {Terahertz Time-Domain Spectroscopy of Boron Nitride Nanotube-Reinforced {{PMMA}} Composites},
  author = {Zhai, Min and Gou, Feilin and Ke, Changhong and He, Wenlong and Zhai, Cong and Locquet, Alexandre and Citrin, D.S.},
  year = 2025,
  journal = {Polymer Testing},
  volume = {147},
  pages = {108812},
  doi = {10.1016/j.polymertesting.2025.108812}
}

@article{bakr2024influence,
  title = {Influence of {{Ce}} and {{Ti}} Oxides Doping on the {{PMMA}} Polymer: Structural, Optical, {{THz}}, Dielectric, and Antimicrobial Characteristics},
  shorttitle = {Influence of {{Ce}} and {{Ti}} Oxides Doping on the {{PMMA}} Polymer},
  author = {Bakr, Ahmed M. and Darwish, Abdelfattah and Azab, A. A. and Makram, B. and Elzwawy, Amir},
  year = 2024,
  journal = {Polymer Bulletin},
  volume = {81},
  pages = {13703--13727},
  doi = {10.1007/s00289-024-05295-w}
}

@article{bakr2025exploring,
  title = {Exploring the Dielectric, {{THz}}, Optical, and Structural Evaluation of Graphene/{{PMMA}} Films for Optoelectronic Devices},
  author = {Bakr, Ahmed M. and Darwish, Abdelfattah and Azab, A. A. and Elzwawy, Amir},
  year = 2025,
  journal = {Polymer Bulletin},
  volume = {82},
  pages = {5771--5795},
  doi = {10.1007/s00289-025-05725-3}
}

@article{ma2017lanthanide,
  title = {Lanthanide Contraction and Chelating Effect on a New Family of Lanthanide Complexes with Tetrakis({{O}}-Isopropyl)Methyle-Nediphosphonate: Synthesis, Structures and Terahertz Time-Domain Spectroscopy},
  shorttitle = {Lanthanide Contraction and Chelating Effect on a New Family of Lanthanide Complexes with Tetrakis({{O}}-Isopropyl)Methyle-Nediphosphonate},
  author = {Ma, Yan and Yang, Yong-Sheng and Jiang, Yu-Han and Li, Yue-Xue and Liu, Min and Li, Zhong-Feng and Han, Hong-Liang and Yang, Yu-Ping and Xin, Xiu-Lan and Jin, Qiong-Hua},
  year = 2017,
  journal = {RSC Advances},
  volume = {7},
  pages = {41651--41666},
  doi = {10.1039/C7RA07888A}
}

@article{kumar2022development,
  title = {Development of {{Nd}} ({{III}})-{{Based Terahertz Absorbers Revealing Temperature Dependent Near-Infrared Luminescence}}},
  author = {Kumar, Kunal and Stefanczyk, Olaf and Nakabayashi, Koji and Mineo, Yuuki and Ohkoshi, Shin-ichi},
  year = 2022,
  journal = {International Journal of Molecular Sciences},
  volume = {23},
  pages = {6051},
  doi = {10.3390/ijms23116051}
}

@article{li2024modulation,
  title = {Modulation on Terahertz Absorption Properties in {{Ln}}{{{\textsuperscript{III}}}} --[{{Ag}}{{{\textsuperscript{I}}}} ({{CN}}){\textsubscript{2}} ] Networks},
  author = {Li, Guanping and Stefanczyk, Olaf and Kumar, Kunal and Mineo, Yuuki and Wang, Lidong and Nakabayashi, Koji and Yoshikiyo, Marie and Chilton, Nicholas F. and Ohkoshi, Shin-ichi},
  year = 2024,
  journal = {Inorganic Chemistry Frontiers},
  volume = {11},
  pages = {3906--3918},
  doi = {10.1039/D4QI00800F}
}

@article{pereira2025dual,
  title = {Dual Spectral and Temporal Encoding in Luminescent Polymeric Films Using a {{EuIII}} Complex and a Persistent Phosphor for Anti-Counterfeiting Applications},
  author = {Pereira, Tayne P. and Canisares, Felipe S. M. and {de Araujo-Neto}, Jo{\~a}o H. and Ellena, Javier and Rodrigues, Lucas C. V. and Brito, Hermi F. and {Bispo-Jr}, Airton G.},
  year = 2025,
  journal = {Journal of Materials Chemistry C},
  volume = {13},
  pages = {19788--19796},
  doi = {10.1039/d5tc02512e}
}

@article{dias2026optimizing,
  title = {Optimizing {{Aperture Geometry}} in {{THz-TDS}} for {{Accurate Spectroscopy}} of {{Quantum Materials}}},
  author = {Dias, Laura O. and Stefanato, Eduardo D. and Kawahala, Nicolas M. and Hernandez, Felix G. G.},
  year = 2026,
  journal = {Brazilian Journal of Physics},
  volume = {56},
  pages = {35},
  doi = {10.1007/s13538-025-01973-w}
}

@article{vanexter1989terahertz,
  title = {Terahertz Time-Domain Spectroscopy of Water Vapor},
  author = {{van Exter}, Martin and Fattinger, {\relax Ch}. and Grischkowsky, D.},
  year = 1989,
  journal = {Optics Letters},
  volume = {14},
  pages = {1128},
  doi = {10.1364/OL.14.001128}
}

@article{marulanda2025windowing,
  title = {Windowing in {{Terahertz Time-Domain Spectroscopy}}: {{Resolving Resonances}} in {{Thin-Film Samples}}},
  shorttitle = {Windowing in {{Terahertz Time-Domain Spectroscopy}}},
  author = {Marulanda, Esteban and Costa, Fernanda L. and Kawahala, Nicolas M. and Hernandez, Felix G. G.},
  year = 2025,
  journal = {Journal of Infrared, Millimeter, and Terahertz Waves},
  volume = {46},
  pages = {75},
  doi = {10.1007/s10762-025-01092-2}
}

@article{freitas2025optical,
  title = {Optical Analysis of {{3D}}-Printed Terahertz Waveplates from Common Thermoplastics},
  author = {Freitas, Gabriel F. and Roque, Lucas T. and Kawahala, Nicolas M. and Hernandez, Felix G. G.},
  year = 2026,
  journal = {Scientific Reports},
  volume = {16},
  pages = {2532},
  publisher = {Nature Publishing Group},
  doi = {10.1038/s41598-025-32267-5}
}

@article{jepsen2019phase,
  title = {Phase {{Retrieval}} in {{Terahertz Time-Domain Measurements}}: A ``How to'' {{Tutorial}}},
  shorttitle = {Phase {{Retrieval}} in {{Terahertz Time-Domain Measurements}}},
  author = {Jepsen, Peter Uhd},
  year = 2019,
  journal = {Journal of Infrared, Millimeter, and Terahertz Waves},
  volume = {40},
  pages = {395--411},
  doi = {10.1007/s10762-019-00578-0}
}

\end{document}